\documentclass[aps,prl,reprint,superscriptaddress,nofootinbib,floatfix]{revtex4-2}
\usepackage{amsmath,amssymb,bm,graphicx}
\usepackage[T1]{fontenc}
\usepackage{lmodern}
\usepackage[colorlinks=true,citecolor=blue,linkcolor=blue,urlcolor=blue]{hyperref}

\usepackage{tikz}
\usetikzlibrary{arrows.meta,decorations.pathmorphing}

\newcommand{\dd}{\mathrm d}
\newcommand{\e}{\mathrm e}
\newcommand{\Dint}{\mathcal D_{\mathrm{int}}}
\newcommand{\Emem}{E_{\mathrm{mem}}}
\newcommand{\argmax}{\operatorname*{arg\,max}}

\newcommand{\Fmem}{\Delta\mathcal F_{\mathrm{neq}}}

\begin{document}
\title{Memory Storage and Dissipation Select Maximal Kovacs Response}
\author{André Degro}
\affiliation{Institute of Physics, University of Freiburg, 79104 Freiburg, Germany}
\author{José López-Molina}
\affiliation{Department of Health Sciences and Technology, ETH Zürich, Zürich 8092, Switzerland}
\author{Arturo Moncho-Jordá}
\email{moncho@ugr.es}
\affiliation{Department of Applied Physics, University of Granada, 18071 Granada, Spain}
\affiliation{Institute
Carlos I for Theoretical and Computational Physics, University of Granada, 18071 Granada, Spain}
\author{Joachim Dzubiella}
\email{joachim.dzubiella@physik.uni-freiburg.de}
\thanks{Corresponding author}
\affiliation{Institute of Physics, University of Freiburg, 79104 Freiburg, Germany}

\date{\today}
\begin{abstract}
The non-monotonic Kovacs excursion is a memory effect that reveals hidden nonequilibrium structure even when an observable matches its final equilibrium value. But which preparation produces the maximal Kovacs hump,
and what is its thermodynamic signature?
Here, for a linear
overdamped generalized Langevin equation in a mechanical (displacement-force) interpretation and a positive exponential memory spectrum, we derive exact overlap identities linking matched Kovacs (two-step) responses to one-step relaxation. It follows that the largest displacement hump selects the maximum stored memory
energy, whereas the largest internal-force hump selects the maximum
internal dissipative power. In each case, the optimal waiting time
also equals the subsequent delay to the hump peak. We exemplify our results for hard-sphere colloids under piston
compression, where the storage quantity is the nonequilibrium free-energy
excess relative to equilibrium at the instantaneous piston position.
\end{abstract}
\maketitle

\textit{Introduction.---}Memory allows systems with the same observed
state to respond differently to perturbations because unresolved degrees of freedom
retain the effects of earlier driving~\cite{Keim2019,Patron2023,ZhaoHartichGodec2024,Teza2026}.
Connecting this hidden structure to thermodynamic storage and
dissipation is a central challenge in nonequilibrium
physics~\cite{Seifert2012,Sekimoto2010,Bouchbinder2010,Peyrard2020,SchwarzKolomeiskyGodec2026}. The Kovacs protocol provides a direct probe of memory. Following an initial perturbation, the system relaxes for a waiting time before the control parameter is switched to a value for which the observable already matches its equilibrium value. Despite this apparent equilibration, the observable subsequently departs from that value before returning to it, revealing memory of the preceding evolution~\cite{Kovacs1964Classic,Kovacs1979,Prados2010,DegroDzubiellaUnpublished}. This nonmonotonic excursion, commonly displayed with a single extremum called the Kovacs hump,
can be an overshoot or an undershoot. 
Across experiments and models, Kovacs-like memory
effects occur in polymers and glass-forming liquids, spin systems,
granular matter, active particles, colloidal glasses and gels,
disordered mechanical materials, frictional interfaces, biological
networks, and optically levitated nanoparticles~\cite{
PlataPrados2017,RuizGarcia2014,Mossa2004,Tong2023,Trizac2014,
Prados2014,Kuersten2017,Peng2016,Groh2025,Mandal2025,Chen2023,
Lahini2017,Dillavou2018,Morgan2020,Ghadai2026,Militaru2021,VegaReyes2026}.

The existence of a Kovacs hump demonstrates incomplete equilibration. It raises the question which preparation or protocol  produce the largest memory-mediated excursion or which thermodynamic quantity
selects that preparation. This question also depends on the observable: for example, in a mechanical interpretation, 
matching a displacement observable and matching an internal force observable impose
different constraints on the same nonequilibrium state. Designing driving protocols and initial states offers routes
to steer nonequilibrium relaxation~\cite{SchmiedlSeifert2007,
Prados2021,Teza2026}, with memory providing additional
opportunities for control~\cite{Loos2024,Monter2025}.

In this Letter, we establish an exact thermodynamic
principle for maximizing Kovacs memory. Building on
the linear-response relation between Kovacs excursions
and one-step relaxation
\cite{Prados2010,DegroDzubiellaUnpublished},
we derive overlap identities for an overdamped GLE
with a positive memory spectrum. These show that the
largest matched displacement hump selects maximal
stored memory energy, whereas the largest matched
internal-force hump selects maximal internal
dissipative power. The identities determine both
maximal heights and optimal waiting times, and show
that the subsequent peak delay equals the optimal
waiting time. We extend the results to suitable
continuous spectra and connect them to density
relaxation in hard-sphere colloids under piston
compression.

\textit{Model and thermodynamic embedding.---}Let $m(t)$ be a displacement-like observable and $f(t)$ its conjugate force. We consider the deterministic  GLE~\cite{Zwanzig1961,Mori1965,Zwanzig2001,
Schilling2022,Dalton2025} 
\begin{equation}
 \gamma_0\dot m(t)+\int_{-\infty}^{t}K(t-u)\dot m(u)\,\dd u
 =-km(t)+f(t).
 \label{eq:gle}
\end{equation}
Here $k>0$ is a stiffness, $\gamma_0>0$ an instantaneous friction, $K(t)=\sum_{\alpha=1}^{n}a_\alpha\e^{-t/\tau_\alpha}$ the friction memory kernel, $a_\alpha>0$ memory stiffnesses, and $\tau_\alpha>0$ memory times; $\gamma_\alpha=a_\alpha\tau_\alpha$ are internal friction coefficients.   The GLE is represented exactly by memory forces $q_\alpha:= \int_{-\infty}^t a_\alpha e^{-(t-u)/\tau_\alpha} \dot m(u)$ using the Markovian embedding
~\cite{Jung2018,Klippenstein2021}
\begin{equation}
 \begin{gathered}
 \gamma_0\dot m=f-p,\qquad p=km+\sum_\alpha q_\alpha,\\
 \tau_\alpha\dot q_\alpha=-q_\alpha+\gamma_\alpha\dot m.
 \end{gathered}
 \label{eq:embedding}
\end{equation}
The system is initially fully relaxed at $f=0$ for $t<0$,
with $m=0$ and all memory forces $q_\alpha=0$. Appendix~\ref{app:spectrum} expresses the embedding as
relaxation in a common quadratic potential with symmetric
positive mobility; its spectrum is detailed in the Supplemental
Material (SM), Sec.~S1~\cite{SupplementalMaterial}. We use the term reciprocity to denote this deterministic gradient
structure. The positive memory spectrum admits this
reciprocal realization without any assumption about thermal
noise or a fluctuation--dissipation relation. We consider the internal resisting force $p$ as a second observable (in principle also accessible through measurement of $m(t)$ for known $f(t)$), with equilibrium value $p_{\mathrm{eq}}=f$. In equilibrium we also have $m_{\mathrm{eq}}=f/k$. 

Each memory mode can be represented by a Maxwell element: a spring of stiffness $a_\alpha$ in series with a dashpot of friction $\gamma_\alpha$~\cite{Ferry1980}. A dashpot is a viscous element that dissipates work as it moves. Writing its displacement as $y_\alpha$, the spring deformation is $m-y_\alpha$ and its force is $q_\alpha=a_\alpha(m-y_\alpha)$. Integrating that force over the deformation gives the stored spring energy $a_\alpha(m-y_\alpha)^2/2=q_\alpha^2/(2a_\alpha)$. The dashpot instead dissipates power $q_\alpha^2/\gamma_\alpha$. Summing the branches gives the power balance equation  (SM, Sec.~S2~\cite{SupplementalMaterial})
\begin{equation}
 \begin{gathered}
 \Emem=\frac12\sum_\alpha\frac{q_\alpha^2}{a_\alpha},\qquad
 \Dint=\sum_\alpha\frac{q_\alpha^2}{\gamma_\alpha},\\
 \frac{\dd}{\dd t}\left(\frac{k m^2}{2}+\Emem\right)
 =f\dot m-\gamma_0\dot m^2-\Dint.
 \end{gathered}
 \label{eq:balance}
\end{equation}
Thus, $\Emem$ is internally stored energy, whereas the internal dissipation $\Dint$ is a rate of energy loss and excludes instantaneous-friction dissipation ($\gamma_0\dot m^2$) at external power $f\dot m$. For an initially equilibrated harmonic stochastic realization
with fluctuation--dissipation noise at a common temperature
$T$, $\Dint/T$ is the internal contribution to the
mean-driven entropy-production rate. At displacement matching (switching at the second Kovacs step for $m$), one can also show that $\Emem$ equals the remaining excess potential relative to the final equilibrium (cf.~SM, Sec.~S2~\cite{SupplementalMaterial}).






\begin{figure}
    \centering
    \includegraphics[width=1\linewidth]{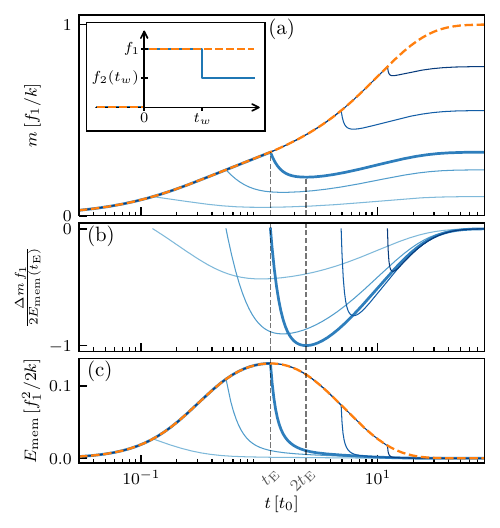}
    \caption{The maximum storage (memory) energy sets the maximum Kovacs hump for the displacement observable $m$.
    (a)~The inset shows the two different protocols: The direct protocol from 0 to $f_1$ (orange dashed line) and the (two-step) Kovacs protocol with a switch at waiting time $t_w$ to $f_2$ (solid blue line). Main plot: The Kovacs responses for $m(t)$ are shown in solid lines for different waiting times $t_w$. The latter defines the final force $f_2$, or vice versa. We show curves for a biexponential memory kernel ($a_1=2\,k, \tau_1 =3\,t_0, a_2=k, \tau_2=0.5\,t_0,$ with $t_0 = \gamma_0/k$) for the waiting times $t_w/t_0=0.1,\,0.5,\,1.25,\,4.9,\text{ and }12.1$ (from left to right). The orange dashed line shows the corresponding response to the direct protocol.
    (b) Kovacs humps $\Delta m(t)$ for the different waiting times. The height reaches its extremum at $t_{\rm peak}^* = 2t_E$ (right vertical dashed line), when the switch is performed at the maximum of the storage energy at time $t_E$ of the one step protocol (left vertical dashed line). The maximum height is then given by Eq.~\eqref{eq:theorem}.
    (c) Storage energy $E_{\mathrm mem}$ of the one step protocol (dashed orange line) and of the different Kovacs protocols (solid blue lines). The one-step storage energy peaks at
$t_E=t_{w,m}^{*}$.}
    \label{fig:max_hhump_gle}
\end{figure}

\textit{Maximal Kovacs response.---}
For the Kovacs protocol we impose that the force is zero for $t<0$,  $f_1>0$ for $0<t<t_w$ and
$0<f_2<f_1$ thereafter (Inset in Fig.~\ref{fig:max_hhump_gle}(a)).
The time $t_w$ is the Kovacs waiting time (or switching time).  It selects $f_2$ such that the observable has its equilibrium value at the switch. Thus varying $t_w$ scans the
matched final forces at fixed $f_1$.  As a reference, consider the uninterrupted direct
relaxation following the force step $0\to f_1$.
We denote this trajectory by the superscript $(1)$ and
define the normalized relaxation functions
$R_m(t)=1-{k\,m^{(1)}(t)}/{f_1}$ and
 $R_p(t)=1-{p^{(1)}(t)}/{f_1}$.
These functions measure the remaining deviations from
the respective equilibrium values at force $f_1$.
For the positive memory spectrum considered here, both
decrease strictly from one to zero. For a chosen waiting
time $t_w$, matching either observable $X=m$ or $p$ to
its final equilibrium value uniquely determines
$f_2=f_1[1-R_X(t_w)]$. 
Let $s\geq0$ denote the time after the switch, and
define the deviations from final equilibrium as
$\Delta m=m-f_2/k$ and $\Delta p=p-f_2$.

Because the dynamics is linear, the two-step response
is the sum of the responses to the initial step $f_1$
and the subsequent change $f_2-f_1$.
After imposing the matching condition, the remaining
excursion is proportional to
$R_X(t_w)R_X(s)-R_X(t_w+s)$.
The reciprocal structure of the embedded dynamics
allows this difference to be expressed entirely through
the internal forces along the uninterrupted one-step
trajectory (Appendix~\ref{app:overlaps}):
\begin{align}
 \Delta m(t_w+s)&=-\frac1{f_1}\sum_\alpha
       \frac{q_\alpha^{(1)}(t_w)q_\alpha^{(1)}(s)}{a_\alpha},
       \label{eq:humpm}\\
 \Delta p(t_w+s)&=-\frac{\gamma_0}{f_1}\sum_\alpha
       \frac{q_\alpha^{(1)}(t_w)q_\alpha^{(1)}(s)}{\gamma_\alpha}.
       \label{eq:humpp}
\end{align}
The two equations apply to displacement matching and
internal-force matching, respectively.

Each sum pairs the force in a given memory element
at time $t_w$ with its force at time $s$ along that
same reference trajectory.
We refer to these weighted scalar products as overlaps.
Their thermodynamic meaning becomes transparent when $s=t_w$, and the two force vectors coincide: the sum in
Eq.~\eqref{eq:humpm} is then $2\Emem^{(1)}(t_w)$,
whereas that in Eq.~\eqref{eq:humpp} is
$\Dint^{(1)}(t_w)$, following from Eq.~(\ref{eq:balance}). 
The identities therefore connect the observable
Kovacs excursion to the hidden spring deformations,
weighted either by their stored energy or by the
power they dissipate. The excursion at absolute time $2t_w$ therefore
determines the stored memory energy or internal
dissipative power at the switching time $t_w$,
via Eqs.~\eqref{eq:humpm} and~\eqref{eq:humpp}, respectively. For a general waiting time, this excursion need not
coincide with the hump peak.

Define the absolute hump height at a given waiting time as
$H_X(t_w)=\max_{s\geq0}|\Delta X(t_w+s)|$, and its maximum
over matched protocols as $H_{X,\max}=\max_{t_w\geq0}H_X(t_w)$.
Cauchy--Schwarz bounds each overlap by the product of
the corresponding vector norms, which cannot exceed
the largest squared norm along the one-step trajectory.
Choosing both times at the same norm maximizer attains
this global bound (Appendix~\ref{app:overlaps}).
Thus no unequal-time pair can yield a larger excursion.
This gives the central result
\begin{equation}
 {\begin{aligned}
 H_{m,\max}&=\frac{2\Emem^{(1)}(t_E)}{f_1},
 &t_E&\in\argmax_{t\geq0}\Emem^{(1)}(t),\\
 H_{p,\max}&=\frac{\gamma_0\Dint^{(1)}(t_D)}{f_1},
 &t_D&\in\argmax_{t\geq0}\Dint^{(1)}(t),
 \end{aligned}}\label{eq:theorem}
\end{equation}
where the waiting times for the optimal protocols are given by
\begin{equation}
t_{w,m}^{*}=t_E,\qquad
t_{w,p}^{*}=t_D.
\label{eq:times}
\end{equation}

The hump reaches its maximum at $t_{\mathrm{peak},m} =2 t_{w,m}^{*}$ and $t_{\mathrm{peak},p} = 2 t_{w,p}^{*}$ when $m$ or $p$ is observed, respectively.
The maximal hump thus peaks one waiting-time interval after
the switch (Fig.~\ref{fig:max_hhump_gle}(b) and (c)).
This fixes the corresponding final force as
$f_{2,X}^{*}=f_1[1-R_X(t_{w,X}^{*})]$.
For the positive spectra and positive initial force step considered here, the matched excursions in $m$ and $p$ are undershoots relative to their respective final equilibrium values. Beyond determining the optimal timing,
Eq.~\eqref{eq:theorem} gives a thermodynamic measure
of the largest observable memory response:
for a fixed initial force step $0\to f_1$, the maximal
displacement hump measures the peak stored memory
energy, whereas the maximal internal-force hump
measures the peak internal dissipative power during
one-step relaxation. The matching observable thus determines
which thermodynamic aspect of memory is revealed.
Fig.~\ref{fig:max_hhump_gle} demonstrates the whole behavior for the displacement variable $m$. The analogous plot for the observable $p$ is presented in Fig.~S2 in the SM~\cite{SupplementalMaterial}. 

The results can be interpreted as follows:
At displacement matching, the visible coordinate
momentarily assumes its final equilibrium value,
while the internal springs remain deformed.
Their relaxation produces the subsequent excursion.
Force matching instead momentarily stops the visible
motion, $\dot m(t_w^+)=0$, while the deformed internal
springs continue to drive the dashpots, thereby
changing the resisting force.

A few notes are in order: First, while the internal dissipative power has 
an intermediate maximum, the total dissipative power instead monotonically
decreases after the initial step (SM, Sec.~S2~\cite{SupplementalMaterial}).
Second, building on the  linear-response connection between one-step relaxation and Kovacs response
\cite{Prados2010,DegroDzubiellaUnpublished}, the thermodynamic quantities selecting
the maxima can be reconstructed from a single step response
(SM, Sec.~S3~\cite{SupplementalMaterial}). 
Third, for one Maxwell branch only (i.e., only one memory time), $\Emem=\tau_1\Dint/2$, so the two optimal waiting times coincide (SM, Sec.~S2~\cite{SupplementalMaterial}).
With several distinct memory times, slower modes
contribute more strongly to storage relative to
dissipation. Consequently, the two maxima can occur
at different times.
Fourth, the results also extend beyond finite sums of exponentials to
continuous positive memory spectra, provided the overlaps
converge and finite maxima are attained (SM, Sec.~S4~\cite{SupplementalMaterial}).
The theorem does not apply to arbitrary memory
kernels or nonlinear dynamics, but can approximately describe the linear
response of a more complex system, as we demonstrate next
for the case of colloidal compression.

\textit{Hard-sphere colloids under piston compression.---}A hard-sphere suspension confined between a wall and an overdamped moving piston (i.e., in a quasi-1D setup) provides a concrete application~\cite{MonchoJorda2026,MonchoJorda2027}. We model it with dynamic density functional theory (DDFT) ~\cite{MarconiTarazona1999,ArcherEvans2004,TeVrugt2020,Roth2010}. Let $L$ be the piston position, $A$ its area, $P$ the fluid pressure on the piston, and $\zeta$ its friction. The boundary obeys $\zeta\dot L=A(P-P_{\mathrm{ext}})$. Around equilibrium at $(L_0,P_0)$, the GLE variables are the compression $m=L_0-L$, applied force $f=A(P_{\mathrm{ext}}-P_0)$, and resisting fluid force $p=A(P-P_0)$, with $\gamma_0=\zeta$. Internal degrees of freedom are the unresolved modes of the particle density profile $\rho(z,t)$.

Hard spheres have no finite pair-potential energy in allowed configurations, but density redistribution changes configurational entropy and packing correlations. A particle pile-up near the piston can therefore release free energy as it spreads into the chamber, even without releasing pair-potential energy~\cite{MonchoJorda2026,MonchoJorda2027}. The relevant DFT functional~\cite{Evans1979, HansenMcDonald2013} is $\mathcal F[\rho;L]=\mathcal F_{\mathrm{id}}[\rho]+\mathcal F_{\mathrm{ex}}[\rho]+A\int\rho V_{\mathrm{ext}}\,\dd z$, that is, covering ideal, excess, and external parts, where $V_{\mathrm{ext}}$ is the wall-colloid interaction energy. Define its canonical equilibrium minimum $\mathcal F_{\mathrm{eq}}(L)$ at fixed distance $L$. The nonequilibrium structural storage counterpart is
\begin{equation}
 {\Fmem(t)=\mathcal F[\rho(t);L(t)]
                  -\mathcal F_{\mathrm{eq}}(L(t))\geq0.}
 \label{eq:fluidstorage}
\end{equation}
This is a nonequilibrium free-energy excess, not the usual equilibrium hard-sphere excess functional $\mathcal F_{\mathrm{ex}}$.  Subtracting $\mathcal F_{\mathrm{eq}}(L)$ removes the equilibrium compression contribution and isolates the free energy stored in the unequilibrated density profile.

\begin{samepage}
The diffusive dissipative power and the storage balance are then~\cite{Schmidt2022}
\begin{align}
 \mathcal D_{\mathrm{fluid}}&=k_BT A\int\frac{J(z,t)^2}{D\rho(z,t)}\,\dd z,
 \label{eq:fluiddiss}\\
 \dot\Fmem&=-A[P-P_{\mathrm{eq}}(L)]\dot L
                -\mathcal D_{\mathrm{fluid}},
 \label{eq:fluidstoragebalance}
\end{align}
\end{samepage}
where $J$ is particle current, $D$ the particle diffusion coefficient, and $P_{\mathrm{eq}}(L)=-A^{-1}\partial_L\mathcal F_{\mathrm{eq}}$. The piston friction $\zeta\dot L^2$ is excluded from $\mathcal D_{\mathrm{fluid}}$. Equation~\eqref{eq:fluidstoragebalance} expresses loading by excess pressure and release by diffusion (SM, Sec.~S5~\cite{SupplementalMaterial}).

For the mapping to the linear GLE, we need to retain quadratic deviations of
$\mathcal F+AP_0L$ about a stable equilibrium and evaluate
the DDFT mobility at that state. Density deviations from the conditional
equilibrium profile at fixed piston position serve as hidden
coordinates. Their reciprocal linear relaxation decomposes
into modes with positive decay rates; eliminating these modes
generates a positive sum of exponential memory kernels.
Appendix~\ref{app:fluidlinear} gives the constructive derivation.

\textit{Piston position versus internal pressure matching.---}
We now derive the predictions of the linearized
theory for both matching protocols and subsequently
test their validity at finite compression using
nonlinear DDFT. Both Kovacs protocols (for $P$ or $L$) impose
$P_{\mathrm{ext}}=P_1$ for $0<t<t_w$ and
$P_{\mathrm{ext}}=P_f$ thereafter, starting at equilibrium
pressure $P_0$. They differ in the matched observable ($P$ or $L$) and switching time.
At fixed $P_0,P_1$, varying the final $P_f$ selects matching times
along the same compression trajectory.

Position matching chooses $L(t_w)=L_{\mathrm{eq}}(P_f)$.
The unequilibrated density generally exerts a pressure different
from $P_f$, displacing the piston before it returns. Define
 $H_L(P_f)=\max_{s\geq0}
 |L(t_w+s)-L_{\mathrm{eq}}(P_f)|$.
For position matching, conditional minimization removes
the relaxed compression term from the quadratic potential,
leaving $\Fmem^{\rm quad}=\frac12\sum_\alpha q_\alpha^2/a_\alpha
=\Emem$ (Appendix~\ref{app:fluidlinear}). Thus the memory springs
represent the free-energy cost of unequilibrated density,
including entropic storage, rather than microscopic
pair-potential energy. Since $m=L_0-L$, Eq.~\eqref{eq:theorem} likewise relates the maximal
position hump to stored structural free energy:
\begin{equation}
\begin{aligned}
H_{L,\max}
&=\frac{2\Fmem^{\mathrm{quad},(1)}(t_F)}
        {A(P_1-P_0)},\\
t_{w,L}^{*}
&=t_F,\qquad
t_F\in\arg\max_{t\geq0}
\Fmem^{\mathrm{quad},(1)}(t).
\end{aligned}
\label{eq:positionmax}
\end{equation}
with optimal final pressure
$P_{f,L}^{*}=P_{\mathrm{eq}}(L^{(1)}(t_F))$. Here $H_{X,\max}=\max_{P_f}H_X(P_f)$ for each
matched protocol at fixed $P_0$ and $P_1$.

Pressure matching chooses $P(t_w)=P_f$. The piston is then
momentarily at rest, $\zeta\dot L=A(P-P_f)=0$, but continued
density relaxation generates a pressure excursion of height
$ H_P(P_f)=\max_{s\geq0}|P(t_w+s)-P_f|$.
The force overlap, Eq.~\eqref{eq:humpp}, applies with
$p=A(P-P_0)$ and $\Dint=\mathcal D_{\mathrm{fluid}}^{\rm quad}$, the quadratic diffusive dissipation. Equation~\eqref{eq:theorem}, with $f_1=A(P_1-P_0)$ and
$H_p=AH_P$, gives the maximal pressure hump and its
optimal waiting time:
\begin{equation}
\begin{aligned}
H_{P,\max}
&=\frac{\zeta \mathcal D_{\mathrm{fluid}}^{\mathrm{quad},(1)}(t_D)}
        {A^2(P_1-P_0)},\\
t_{w,P}^{*}
&=t_D,\qquad
t_D\in\arg\max_{t\geq0} \mathcal
D_{\mathrm{fluid}}^{\mathrm{quad},(1)}(t).
\end{aligned}
\label{eq:pressuremax}
\end{equation}
The optimal final pressure is $P_{f,P}^{*}=P^{(1)}(t_D)$.

For $P_0<P_f<P_1$, the linear theory predicts a
pressure undershoot, $P(t_w+s)<P_f$, under pressure
matching and a position overshoot,
$L(t_w+s)>L_{\mathrm{eq}}(P_f)$, under position
matching, since $m=L_0-L$~\cite{MonchoJorda2027}.
Both heights are absolute deviations. In either
optimal protocol, the hump peaks at
$s_{\mathrm{peak}}^{*}=t_w^{*}$ after switching,
or $t_{\mathrm{peak}}^{*}=2t_w^{*}$ after the
initial step. With several memory times, the two
optimal waiting times generally differ. Even when
they coincide, the optimal final pressures can differ
because the matching conditions differ.

\begin{figure}[tbp]
 \centering
    \includegraphics[width=1\linewidth]{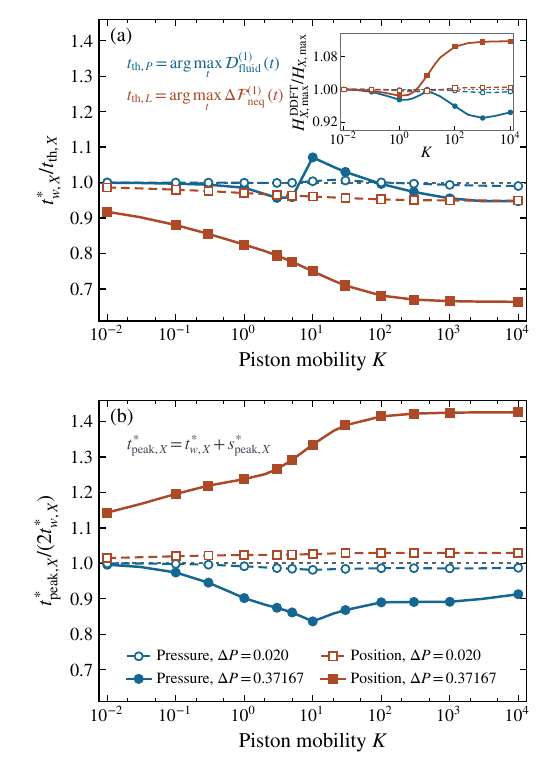}
 \caption{Tests of the linear GLE predictions versus the nonlinear
DDFT results for colloids under piston compression with piston position $L$ and internal pressure $P$~\cite{MonchoJorda2027}. Blue circles denote pressure matching and red squares
position matching. Open symbols show $\Delta P=P_1-P_0=0.020$;
filled symbols show $\Delta P=0.37167${, with $P_0 = 0.12833$. Pressures are in units of $k_{\rm B}T/R^3$ and the piston mobility $K$ in units of $K_{\rm u} = R^4/(k_{\rm B}T\tau_{\rm B})$, where $R$ is the particle radius and $\tau_{\rm B} = R^2/D$ the Brownian time.}
(a) Optimal waiting time $t_{w,X}^{*}$ divided by
$t_{\mathrm{th},X}$, the time maximizing the full nonlinear
one-step quantity $\mathcal D_{\mathrm{fluid}}^{(1)}$
for $X=P$ or $\Delta\mathcal F_{\mathrm{neq}}^{(1)}$
for $X=L$, following the uninterrupted step $P_0\to P_1$.
(b) Absolute hump-peak time
$t_{\mathrm{peak},X}^{*}=t_{w,X}^{*}+s_{\mathrm{peak},X}^{*}$,
divided by $2t_{w,X}^{*}$.
Both ratios equal unity in the reciprocal linear theory
(dotted lines). At each $K$, the absolute hump height is
maximized over matched final pressures $P_f$. {The inset in (a) shows the maximum DDFT hump height divided by
its one-step estimate, $H_{X,\max}^{\rm DDFT}/H_{X,\max}$.
This estimate uses the peak fluid dissipation for pressure
[Eq.~\eqref{eq:pressuremax}] and the peak structural free-energy
excess for position [Eq.~\eqref{eq:positionmax}], both evaluated
during the full nonlinear one-step compression.}}
 \label{fig:colloids}
\end{figure}

Eqs.~\eqref{eq:pressuremax} and \eqref{eq:positionmax}
are exact for the reciprocal linearization, with storage
and dissipation evaluated to quadratic order.
{Fig.~\ref{fig:colloids} tests the timing and amplitude predictions
using the full nonlinear DDFT. Panel~(a) compares the optimal waiting
time for each observable with the time of its one-step thermodynamic
maximum. Panel~(b) tests $t_{\mathrm{peak},X}^{*}=2t_{w,X}^{*}$.
We can indeed confirm that both timing ratios are close to unity for the smaller pressure step,
for which the density dynamics samples a narrower range of
thermodynamic curvatures and mobilities.}
{For the larger pressure step, agreement worsens: the growing contribution of early diffusive currents near the piston shifts peak dissipation ahead of the waiting time that maximizes the subsequent pressure undershoot, producing also the local rise in Fig.~\ref{fig:colloids}(a) near \(K=10\).}
Slower piston motion (low $K$) generally reduces these departures
by allowing the density profile more time to relax during
compression, although it does not eliminate nonlinearities
in the equilibrium equation of state.
We observe that larger jumps produce greater departures for position ($L$)
than for pressure ($P$) matching. This may reflect the nonlinear equation of state and changing free-energy curvature entering the position prediction, whereas pressure matching directly stops the piston through the exact force balance. This distinction suggests greater robustness, not nonlinear exactness, of the pressure relation. 
{Finally, the inset in Fig.~\ref{fig:colloids}(a) compares the maximum two-step
hump heights with estimates obtained by inserting the full one-step
maxima of fluid dissipation and structural free-energy excess into
Eqs.~\eqref{eq:pressuremax} and \eqref{eq:positionmax}, respectively.
For the smaller pressure step, both estimates almost perfectly agree  with the DDFT
heights (to within $1\%$) at all sampled mobilities. For the larger
step at high mobility, the pressure undershoot is shallower than
predicted from dissipation, and the position overshoot is larger
than predicted from stored free energy (see Fig.~S3 and Sec.~S5.C of the SM~\cite{SupplementalMaterial} for comparison with the
fully linearized prediction).}

\textit{Conclusion.---} We showed within a linear viscoelastic framework that the maximal Kovacs response distinguishes two measures
of hidden nonequilibrium excitation: stored energy for
displacement matching and dissipative power for
internal-force matching. The exact relations fix both
the maximal excursion and its timing, providing
thermodynamic criteria for choosing the preparation. We demonstrated the applicability of the results in a system of highly nonlinear nonequilibrium colloids. Future  work should test it in other example systems
with several relaxation scales and quantify departures from the
linear prediction under finite-amplitude compression. Extensions
to nonlinear or nonreciprocal dynamics require identifying which
parts of the overlap structure survive. Another perspective concerns optimization of nonequilibrium pathways in terms of thermodynamic cost or speed using multi-step protocols with variable waiting times~\cite{SchmiedlSeifert2007,
Prados2021,Teza2026,Loos2024,Monter2025}.


{\it Acknowledgments--}
A.M.J. and J.L.M. acknowledge grant no. PID2022-136540NB-I00 awarded by MICIU/AEI/10.13039/501100011033 and ERDF, a way of making Europe, and Project No. A-EXP-359-UGR23, co-funded by Junta de Andalucía-Consejería de Universidad, Investigación e Innovación and by the European Union under the FEDER Andalucía 2021–2027 program. J.D. acknowledges funding by the Deutsche Forschungsgemeinschaft (DFG) via the Research Unit FOR 5099 “Reducing complexity of nonequilibrium systems” (Project No. 431945604).



\bibliography{memory_pathways_references}

\appendix
\setcounter{secnumdepth}{2}
\section{Reciprocal dynamics and global maximization}
\label{app:spectrum}\label{app:overlaps}

Introduce $y_\alpha$ through $q_\alpha=a_\alpha(m-y_\alpha)$ and
$\gamma_\alpha\dot y_\alpha=q_\alpha$. For
$\bm z=(m,y_1,\ldots,y_n)^T$, the embedding is gradient relaxation:
\begin{equation}
 \begin{gathered}
 U=\frac{km^2}{2}+\frac12\sum_\alpha a_\alpha(m-y_\alpha)^2
   =\frac12\bm z^T\mathsf H\bm z,\\
 \dot{\bm z}=-\mathsf M(\mathsf H\bm z-f\bm e_0).
 \end{gathered}
 \label{em:gradient}
\end{equation}
where $\bm e_0$ selects $m$ and
$\mathsf M=\operatorname{diag}(\gamma_0^{-1},\gamma_1^{-1},\ldots)$.
Both $\mathsf H$ and $\mathsf M$ are symmetric positive definite.
Writing $\bm x=\mathsf M^{-1/2}\bm z$,
$\mathsf B=\mathsf M^{1/2}\mathsf H\mathsf M^{1/2}$, and
$\bm u=\mathsf M^{1/2}\bm e_0$ gives
$\dot{\bm x}=-\mathsf B\bm x+f\bm u$ and $m=\bm u^T\bm x$.
For the uninterrupted step $0\to f_1$, let $\delta\bm x$ denote
the deviation from its final equilibrium. Then
\begin{equation}
 \delta\bm x(t)=-f_1\mathsf B^{-1}e^{-\mathsf Bt}\bm u,
 \qquad \dot{\bm x}(t)=f_1e^{-\mathsf Bt}\bm u.
 \label{em:step}
\end{equation}
Consequently $R_m(t)=k\bm u^T\mathsf B^{-1}e^{-\mathsf Bt}\bm u$
and $R_p(t)=\gamma_0\bm u^Te^{-\mathsf Bt}\bm u$.
They are normalized positive sums of decaying exponentials.
The symmetry of $\mathsf B$ now gives
\begin{align}
 \delta\bm x(t)^T\mathsf B\delta\bm x(s)
    &=\frac{f_1^2}{k}R_m(t+s),\label{em:energy}\\
 \dot{\bm x}(t)^T\dot{\bm x}(s)
    &=\frac{f_1^2}{\gamma_0}R_p(t+s).\label{em:diss}
\end{align}
In physical coordinates the first expression contains the visible
term $k\delta m(t)\delta m(s)$ and the internal term
$\sum_\alpha q_\alpha^{(1)}(t)q_\alpha^{(1)}(s)/a_\alpha$.
The second contains $\gamma_0\dot m(t)\dot m(s)$ and
$\sum_\alpha q_\alpha^{(1)}(t)q_\alpha^{(1)}(s)/\gamma_\alpha$.
Subtracting the visible terms therefore yields
\begin{align}
 \sum_\alpha\frac{q_\alpha^{(1)}(t)q_\alpha^{(1)}(s)}{a_\alpha}
 &=\frac{f_1^2}{k}[R_m(t+s)-R_m(t)R_m(s)],\label{em:im}\\
 \sum_\alpha\frac{q_\alpha^{(1)}(t)q_\alpha^{(1)}(s)}{\gamma_\alpha}
 &=\frac{f_1^2}{\gamma_0}[R_p(t+s)-R_p(t)R_p(s)].\label{em:ip}
\end{align}
For either observable, linear superposition and matching give
\begin{equation}
 \Delta X(t_w+s)=\chi_X f_1
 [R_X(t_w)R_X(s)-R_X(t_w+s)],
 \label{em:matched}
\end{equation}
with $\chi_m=1/k$, $\chi_p=1$, and
$f_2=f_1[1-R_X(t_w)]$.
Equations~\eqref{em:im}--\eqref{em:matched} prove the two main-text
overlap identities. Since $\dot m^{(1)}>0$ and every $q_\alpha^{(1)}$
is its positive exponential convolution, both matched excursions
are undershoots.

For a compact proof of global optimality, define vectors
$Q_{m,\alpha}=q_\alpha^{(1)}/\sqrt{a_\alpha}$ and
$Q_{p,\alpha}=q_\alpha^{(1)}/\sqrt{\gamma_\alpha}$.
Their squared norms are $W_m=2\Emem^{(1)}$ and
$W_p=\Dint^{(1)}$. With $C_m=1/f_1$ and $C_p=\gamma_0/f_1$,
Cauchy--Schwarz implies
\begin{equation}
 |\Delta X(t_w+s)|\leq C_X\sqrt{W_X(t_w)W_X(s)}
                  \leq C_X\max_t W_X(t).
 \label{em:bound}
\end{equation}
Choosing $t_w=s=t_E$ for $X=m$, or $t_w=s=t_D$
for $X=p$, saturates both bounds: the two vectors
are identical. This proves the maximal heights and
optimal times in Eqs.~\eqref{eq:theorem} and \eqref{eq:times}, respectively, with absolute
peak time $t_{\mathrm{peak},X}^{*}=2t_{w,X}^{*}$.  For a nonzero hump and a unique norm maximum,
every maximizing pair must use these times. Degenerate maxima
do not imply uniqueness. For finite positive spectra, $W_X$
vanishes initially and at equilibrium and has a positive finite
maximum whenever memory is present. The continuum extension
requires convergence and attainment of the maxima; sufficient
conditions and step-response reconstruction are given in the
SM~\cite{SupplementalMaterial}. The optimization concerns absolute
excursions; dividing by a varying final force changes it.

\section{Density relaxation as thermodynamic memory}
\label{app:fluidlinear}

Use a fixed spatial domain with the smooth confining potential
$V_{\mathrm{ext}}(z;L)$ included in
$\mathcal F=\mathcal F_{\mathrm{id}}+\mathcal F_{\mathrm{ex}}
+A\int\rho V_{\mathrm{ext}}\,\dd z$.
About a stable equilibrium $(L_0,P_0)$, set $m=L_0-L$.
Let $\bm u_\rho$ represent independent components of
$\delta\rho=\rho-\rho_{\mathrm{eq}}(\cdot;L_0)$ on the
fixed-particle-number subspace $A\int\delta\rho\,\dd z=0$.
The stationary functional $\mathcal G_0=\mathcal F+AP_0L$
has quadratic part
\begin{equation}
 \mathcal G_0^{\rm quad}=\frac12h_{00}m^2+m\bm h^T\bm u_\rho
              +\frac12\bm u_\rho^T\mathsf H_\rho\bm u_\rho.
 \label{em:hessian}
\end{equation}
Here $h_{00}$, $\bm h$, and $\mathsf H_\rho$ are its Hessian
blocks, including derivatives of the wall potential. With consistent
quadrature, the constrained density Hessian and equilibrium DDFT
mobility $\mathsf M_\rho$ are symmetric positive definite.
The mobility derivative does not enter at linear order because
the equilibrium chemical-potential gradient vanishes. Neglecting
hydrodynamic cross mobilities, the linearized equations are
\begin{equation}
 \begin{aligned}
 \zeta\dot m&=f-h_{00}m-\bm h^T\bm u_\rho,\\
 \dot{\bm u}_\rho&=-\mathsf M_\rho(\mathsf H_\rho\bm u_\rho+\bm h m),
 \end{aligned}\qquad f=A(P_{\mathrm{ext}}-P_0).
 \label{em:linear}
\end{equation}
At fixed $m$, the equilibrium density perturbation is
$-\mathsf H_\rho^{-1}\bm h m$. Hence
$\bm v=\bm u_\rho+\mathsf H_\rho^{-1}\bm h m$ measures
departure from equilibrium at the \emph{instantaneous} piston
position. Completing the square gives
\begin{equation}
 \begin{gathered}
 \mathcal G_0^{\rm quad}=\tfrac12 k_{\mathrm{eff}}m^2
                          +\Fmem^{\rm quad},\qquad
 \Fmem^{\rm quad}=\tfrac12\bm v^T\mathsf H_\rho\bm v,\\
 k_{\mathrm{eff}}=h_{00}-\bm h^T\mathsf H_\rho^{-1}\bm h
                 =-A P_{\mathrm{eq}}'(L_0)>0.
 \end{gathered}
 \label{em:storage}
\end{equation}
Thus the storage is the quadratic part of
$\Fmem=\mathcal F[\rho;L]-\mathcal F_{\mathrm{eq}}(L)$, not the
wall energy alone or the conventional excess functional
$\mathcal F_{\mathrm{ex}}$. The subtraction removes relaxed
compression and retains the cost of unequilibrated density.
For hard spheres this cost includes configurational entropy.

Define $\bm w=\mathsf H_\rho^{1/2}\bm v$,
$\bm b=\mathsf H_\rho^{-1/2}\bm h$, and
$\mathsf C=\mathsf H_\rho^{1/2}\mathsf M_\rho\mathsf H_\rho^{1/2}$.
Then
\begin{equation}
 \begin{gathered}
 \zeta\dot m=f-k_{\mathrm{eff}}m-\bm b^T\bm w,\qquad
 \dot{\bm w}=-\mathsf C\bm w+\bm b\dot m,\\
 \Fmem^{\rm quad}=\tfrac12\bm w^T\bm w,\qquad
 \mathcal D_{\mathrm{fluid}}^{\rm quad}=\bm w^T\mathsf C\bm w.
 \end{gathered}
 \label{em:normal}
\end{equation}
The last expression equals
$\dot{\bm u}_\rho^T\mathsf M_\rho^{-1}\dot{\bm u}_\rho$,
the quadratic expansion of the diffusive current dissipation;
it excludes $\zeta\dot L^2$. Eliminating $\bm w(0)=0$ gives
\begin{equation}
 K(t)=\bm b^Te^{-\mathsf Ct}\bm b
     =\sum_\alpha b_\alpha^2 e^{-r_\alpha t},\qquad r_\alpha>0.
 \label{em:kernel}
\end{equation}
In the eigenbasis of $\mathsf C$, set $q_\alpha=b_\alpha w_\alpha$,
$a_\alpha=b_\alpha^2$, $\tau_\alpha=1/r_\alpha$, and
$\gamma_\alpha=a_\alpha\tau_\alpha$. Modes with $b_\alpha=0$
remain unexcited. This is precisely the Maxwell embedding with
$\gamma_0=\zeta$, $k=k_{\mathrm{eff}}$,
$p=A(P-P_0)$, $\Emem=\Fmem^{\rm quad}$, and
$\Dint=\mathcal D_{\mathrm{fluid}}^{\rm quad}$.
It proves the main-text pressure and position predictions for
the reciprocal linearization. Nonquadratic free energy and
state-dependent mobility at finite forcing need not preserve
them. The exact nonlinear power balance alone does not establish
coincident maximizing times. Details of the conditional reference
and power balance are supplied in the Supplemental Material.

\end{document}